%% file: main.tex
\documentclass[final,5p,times,twocolumn]{elsarticle}

\usepackage[T1]{fontenc}
\usepackage[utf8]{inputenc}
\usepackage[expansion=false]{microtype}
\usepackage{amsmath,amssymb}
\usepackage{booktabs}
\usepackage{graphicx}
\usepackage{xcolor}
\usepackage{listings}
\usepackage{tikz}
\usetikzlibrary{positioning}
\usepackage{hyperref}
\usepackage{orcidlink}
\hypersetup{colorlinks=true,allcolors=blue!55!black}
\biboptions{numbers,sort&compress}

\newcommand{\vect}[1]{\mathbf{#1}}
\newcommand{\XL}{TOP3D\_XL}
\journal{Advances in Engineering Software}

\begin{document}
\renewcommand{\bibfont}{\footnotesize}\setlength{\bibsep}{0pt}
\begin{frontmatter}
\title{Single-precision three-dimensional topology optimization in a web browser with WebGPU}

\author[a]{Leonilson Toffoli Pedrini\,\orcidlink{0000-0002-9482-1007}\corref{cor1}}
\ead{leonilson.pedrini01@estudante.ifes.edu.br}
\author[a,b]{Rodolfo G. M. Andrade\,\orcidlink{0000-0003-3956-5941}}
\ead{rodolfo.andrade@ifes.edu.br}
\author[a,c]{Rafael M. Ferro\,\orcidlink{0000-0002-3229-2170}}
\ead{rafael.ferro@ifes.edu.br}
\cortext[cor1]{Corresponding author.}
\affiliation[a]{organization={Programa de P\'os-Gradua\c{c}\~ao em Engenharia Metal\'urgica e de Materiais (PROPEMM), Instituto Federal do Esp\'irito Santo (IFES), Campus Vit\'oria}, addressline={Av. Vit\'oria 1729, Jucutuquara}, city={Vit\'oria}, postcode={29040-780}, state={ES}, country={Brazil}}
\affiliation[b]{organization={Civil Engineering and Buildings Department, Instituto Federal do Esp\'irito Santo (IFES), Campus Vit\'oria}, addressline={Av. Vit\'oria 1729, Jucutuquara}, city={Vit\'oria}, postcode={29040-780}, state={ES}, country={Brazil}}
\affiliation[c]{organization={Mechanical Engineering Department, Instituto Federal do Esp\'irito Santo (IFES), Campus Aracruz}, addressline={Av. Morob\'a 248, Morob\'a}, city={Aracruz}, postcode={29192-733}, state={ES}, country={Brazil}}

\begin{abstract}
Three-dimensional topology optimization usually needs installed software or a dedicated graphics card. WebGPU gives web pages access to the graphics processor, but only in single precision. Browser projects exist, yet the accuracy and cost of complete optimizations at practical sizes remain unreported. This work measures both with TOFWeb3D, an open code that turns a surface mesh into an optimized mesh inside a web page. Its single-precision multigrid solver remains accurate because it forms the element products from displacement differences; the page then checks the compliance in double precision. On 27 test files of up to 0.6 million active voxels, the final compliance stayed within 0.007\% of double precision, and the optimization took a median of 21~s, with a coarse start, on an Intel HD~620 laptop. The designs were almost as stiff as those of an established double-precision code. On an Apple M4 laptop, the page took 52~s from the click to a checked design of an imported part with 3.8 million active voxels, not fully converged. Of four other browser projects, two took 5 to 17 times as long for almost equal stiffness, one took similar times for different stiffness, and one, compared in time only, was faster. Outside the browser, on the same card, one element product took about ten times as long as in the authors' CUDA code, or 1.0 to 1.1 times with a rewritten kernel, not yet in the page. A web page can thus deliver a checked stiffness design without installation.
\end{abstract}

\end{frontmatter}

\section{Introduction}\label{sec:intro}

Topology optimization in three dimensions usually asks for software that must be installed and, on fine grids, for a dedicated graphics card. An engineer who only wants to know where a bracket needs material must therefore install software before the first result. The density-based form of the method finds the stiffest layout for a given amount of material by alternating finite element analyses with design updates \citep{Bendsoe2003}, and in three dimensions these analyses dominate the cost.

WebGPU can lower these barriers. This programming interface gives web pages access to the graphics processing unit (GPU), including the one integrated in an ordinary laptop \citep{WebGPUSPEC}. A page opens without installation, one program serves the GPUs of several vendors, and the geometry can stay on the user's computer. The access has a price, however. The shading language of WebGPU, WGSL, offers 32-bit floating-point arithmetic (single precision) without a native 64-bit scalar \citep{WGSLSPEC}. Each storage binding, the block of memory that a program can address at once, is limited, and the specification guarantees only 128~MiB \citep{WebGPUSPEC}. The central processor must also wait whenever it reads a result back from the GPU. An existing multigrid solver must therefore be redesigned. In single precision the usual product of element matrices and displacements misstates the stiffness, the operators of the coarser levels exceed the memory limit on fine grids, and frequent transfers stall the iteration.

Established codes have made the method easier to use or faster to run, but outside the browser. Ease came from short scripts in two \citep{Sigmund2001,Andreassen2011} and three dimensions \citep{Liu2014,FerrariSigmund2020}, and later from arbitrary geometries \citep{ZuoXie2015} and a graphical interface \citep{Aranda2020Toptimiz3D}. Speed came from the linear solver, through multigrid preconditioning \citep{Amir2014,Qu2025MGGMRES}, sparse storage \citep{Liu2018NarrowBandTO} or condensed macroelements \citep{Yanes2027HiConFEM}, and from the GPU, first on unstructured meshes \citep{ZegardPaulino2013GPU} and then on structured grids of high resolution \citep{Wu2016,Traff2023GPU}, with multigrid preconditioners \citep{MartinezFrutos2017} and in multiscale formulations \citep{Lin2026DGMITO}. A giga-voxel design has been computed on a distributed system \citep{Aage2017}, and on a single computer \XL{} runs a matrix-free multigrid solver in MATLAB \citep{Wang2025TOP3DXL}.

Several of these solvers keep part of the computation in double precision, which WGSL lacks. \citet{HerreroPerez2021} used single precision on several GPUs only in the preconditioner, to avoid convergence problems caused by round-off, and a recent solver lowers the precision only inside the multigrid cycle \citep{Yang2026GMG}. One exception is a matrix-free optimizer in CUDA, the interface of NVIDIA, that works entirely in single precision; one of its compliances differed by 2.5\% from that of the double-precision run \citep{Yang2026Fused}. An earlier Python code by the present authors, TOF3D, showed that the rounding of the element matrix alone can change the responses of final designs by up to 5.4\%, and avoided this error by forming the element products from differences of nodal displacements \citep{Pedrini2026TOF3D}. Two parts of TOF3D, however, need double precision or the central processor: the sums of the inner products and the solution on the coarsest multigrid level.

Interactive tools brought the method closer to the user but left the three-dimensional analysis outside the browser. An early program already offered two-dimensional optimization through a web page, although the calculation ran on a server and was limited to 1000 elements \citep{Tcherniak2001}. Handheld devices were reached later, but through native applications \citep{Aage2013,NobelJorgensen2015}. LayOpt works in the browser, yet it solves two-dimensional truss problems, and on a cloud server \citep{Fairclough2021LayOpt}. The same division between page and solver is found in Tanatloc, whose web interface controls solvers on the host computer, on a cluster or on a cloud platform \citep{Li2025Tanatloc}, and in an earlier application for structural analysis \citep{Calvo2017}.

Since September 2026, open projects have moved the three-dimensional optimization itself into the browser with WebGPU (Table~\ref{tab:related}). Two of them, fea-t2 \citep{FeaT2} and Neravox \citep{Neravox}, interpolate the stiffness by solid isotropic material with penalization (SIMP) and solve the linear systems by conjugate gradients (CG) with a Jacobi preconditioner. A third, realtime-topopt, uses a phase field and aims at real-time response on very large grids \citep{RealtimeTopopt}. The fourth, parts-sim, is a general simulation application that imports parts and includes a SIMP optimization with a multigrid solver \citep{PartsSim}.

The lack of double precision leaves a browser code two main options. One is to correct the solution on the central processor, the only place where a browser offers native 64-bit arithmetic; parts-sim does so whenever the residual on the GPU has dropped tenfold. The other, followed by fea-t2, by Neravox and by this work, is to stay in single precision on the GPU during the whole optimization. It avoids these transfers but is useful only if the accuracy is sufficient. Two of the projects document tests of accuracy: Neravox a complete optimization on $32\times16\times16$ elements, whose compliance lay 0.24\% from that of a double-precision version \citep{Neravox}, and parts-sim single solves \citep{PartsSim}.

What remains unreported for the browser is how complete optimizations behave on parts of practical size: how accurate they are, how long they take, and whether their designs agree with those of established codes. The cost of their main operations against native code is also unknown. Small tests leave these questions open, because rounding errors grow with the grid, as does the cost. No study that measures these aspects together was found in the literature or in the documentation of the four projects, last consulted between 25 and 28 December 2026.

Thus, this work aims to determine what a web browser can deliver in three-dimensional topology optimization through WebGPU, and at what cost. For this purpose the authors developed TOFWeb3D, an open code that takes a part from its surface mesh to an optimized surface mesh inside a web page. The difference form of the element product, the element energies from relative displacements and the general multigrid scheme are inherited from TOF3D, which runs on one NVIDIA card and also treats stress constraints, robust designs, mechanisms and infill. The contributions of this work are:
\begin{itemize}
\item a prediction of the rounding error of the usual element product, and a multigrid optimizer for WebGPU that avoids this error and keeps the inner products and the coarsest level on the GPU, in single precision;
\item measurements of complete optimizations, which show how accurate they remain when this error is avoided, how long they take compared with the four browser projects, and how far their designs agree with those of two established codes; the element product and the linear solver are also timed against a CUDA code;
\item a page that checks the compliance of every binary design, in which each voxel is either solid or void, in double precision on the device of the user.
\end{itemize}

Section~\ref{sec:methods} describes the method, Section~\ref{sec:impl} the software, Section~\ref{sec:results} each study with its results and Section~\ref{sec:checks} the limitations. The complete protocols and tables are in the supplementary material (Sections S1 to S4).

\begin{table*}[t]
\caption{Capabilities of TOFWeb3D and of related codes. Entries for the browser projects follow their documentation and source code in the versions cited. STL and STEP: formats for surface meshes and for solid models; n/s: not stated.}\label{tab:related}
\centering\footnotesize\setlength{\tabcolsep}{4pt}
\begin{tabular*}{\textwidth}{@{\extracolsep{\fill}}lllllll@{}}
\toprule
Code & Runs in & Import & Export & Linear solver & Largest grid offered or reported & Accuracy of designs \\
\midrule
\XL{} \citep{Wang2025TOP3DXL} & MATLAB & Voxels & Voxels & CG, multigrid & 128 million elements & Computes in double precision \\
TOF3D \citep{Pedrini2026TOF3D} & Python, CUDA & Script & Field & CG, multigrid & 33.5 million elements & Against double precision \\
\addlinespace[2pt]
fea-t2 \citep{FeaT2} & Browser & No & No & CG, Jacobi & 400,000 voxels & n/s \\
Neravox \citep{Neravox} & Browser & No & STL & CG, Jacobi & $48\times24\times24$ in the page & Double precision, small grids \\
realtime-topopt \citep{RealtimeTopopt} & Browser & No & No & Nonlinear multigrid & $512\times256\times256$ & Error estimate in its library \\
parts-sim \citep{PartsSim} & Browser, desktop & STL, STEP & STL & CG, multigrid$^{\rm a}$ & 480 voxels along a side & Double precision, single solves \\
\addlinespace[2pt]
TOFWeb3D & Browser, Node.js & STL, voxels & STL, voxels & CG, multigrid & 15.5 million voxels$^{\rm b}$ & Double precision, two codes, \\
 & & & & & & check of every design \\
\bottomrule
\end{tabular*}
\par\smallskip\raggedright $^{\rm a}$Solution corrected in double precision on the central processor during each solve; TOFWeb3D stays in single precision and checks the final design. $^{\rm b}$Padded grid in the browser; 16.7 million in Node.js.\par
\end{table*}

\section{Formulation and numerical method}\label{sec:methods}

TOFWeb3D combines established components: the SIMP interpolation, a density filter, a multigrid preconditioner, the restriction of the work to occupied voxels and the difference form of TOF3D. This section describes them and what WebGPU requires of each. Table~\ref{tab:symbols} lists the symbols.

\begin{table}[t]
\caption{Main symbols. All quantities are dimensionless.}\label{tab:symbols}
\centering\footnotesize
\begin{tabular*}{\columnwidth}{@{\extracolsep{\fill}}ll@{}}
\toprule
Symbol & Meaning \\
\midrule
$n_a$, $N$ & Active voxels; voxels of the padded grid \\
$x_e$, $\tilde x_e$, $E_e$ & Design density, filtered density, modulus \\
$V^*$, $r_{\min}$, $p$ & Volume fraction, filter radius, penalization \\
$\vect u$, $\vect f$, $\vect K$ & Displacement, load, stiffness matrix \\
$C^*$ & Exact compliance of a set of moduli \\
$C_{\rm opt}$ & Filtered compliance, logged by the optimizer \\
$L_1$, $L_2$, $L_3$ & Lower bounds; $L_3$ is the checked compliance \\
$C_{\rm XL}$ & Compliance of a binary design from \XL{} \\
$R$, $J$ & Compliance ratio and overlap of two designs \\
$\Delta x$ & Largest density change in one design step \\
\bottomrule
\end{tabular*}
\end{table}

\subsection{Design problem}\label{sec:problem}
A problem is defined by a voxel model: a Cartesian grid, a set $\Omega$ of $n_a$ active unit cubes, fixed nodal degrees of freedom and one or more load vectors. The modulus is zero outside $\Omega$. Within $\Omega$, the passive set $S$, the preserved material, must remain solid and the free set $D=\Omega\setminus S$ can change. For load cases $\vect f_i$ with weights $w_i$, the design problem is
\begin{equation}
\begin{aligned}
 \min_{\vect x}\quad & C=\sum_i w_i\,\vect f_i^{\mathsf T}\vect u_i,\\
 \text{subject to}\quad &\vect K(\tilde{\vect x})\vect u_i=\vect f_i\quad\text{for every } i,\\
 &\sum_{e\in D}x_e=V^* n_a-|S|,\\
 &0\leq x_e\leq 1\quad(e\in D),
\end{aligned}\label{eq:problem}
\end{equation}
where $\vect x$ collects the design densities, $\vect u_i$ is the displacement under load $\vect f_i$, $\vect K$ the stiffness matrix with the supports imposed, $|S|$ the number of passive elements and $V^*$ the share of $\Omega$ to be kept. The compliance $C$ is the work of the loads, so a lower value means a stiffer design. With a single load case, $w_1=1$ and the index is omitted. The density filter \citep{Bourdin2001} gives, for $e\in D$,
\begin{equation}
 \tilde x_e=\sum_{j\in\Omega}H_{ej}x_j,\qquad H_{ej}=\frac{(r_{\min}-d_{ej})_+}
 {\sum_{k\in\Omega}(r_{\min}-d_{ek})_+},
 \label{eq:filter}
\end{equation}
where $d_{ej}$ is the distance between element centres and $(a)_+=\max(a,0)$. Passive elements contribute to the filter of their neighbours and keep $\tilde x_e=1$. SIMP then assigns each element the modulus
\begin{equation}
 E_e=E_{\min}+(E_0-E_{\min})\tilde x_e^{\,p}
 \label{eq:simp}
\end{equation}
\citep{Bendsoe2003}, where $E_0$ is the modulus of the solid material and $E_{\min}$ a small modulus that keeps $\vect K$ nonsingular. The default values of the optimizer are $E_0=1$, $E_{\min}=10^{-4}$, Poisson's ratio $0.3$, $p=3$, $V^*=0.40$ and $r_{\min}=\sqrt{3}$ voxels; for an imported part the page opens with $V^*=0.35$.

\subsection{Element product in single precision}\label{sec:operator}

The grid uses eight-node hexahedra that share one $24\times24$ stiffness matrix $\vect K^{0}$, integrated with $2\times2\times2$ Gauss points, so the product $\vect y=\vect K\vect u$ needs no assembly. One GPU thread computes the three components of $\vect y$ at one node $a$ from the eight elements that share it,
\begin{equation}
\vect{y}_a = \sum_{e \ni a} E_e \sum_{b \in e} \vect{K}^{0}_{ab}\,\vect{u}_b ,
\label{eq:matvec}
\end{equation}
where $\vect{K}^{0}_{ab}$ is the $3\times3$ block that couples the local nodes $a$ and $b$. This is the usual product, called the direct form below.

In single precision the direct form misstates the stiffness, and the error can be predicted. Rounding replaces $\vect K^0$ by $\vect K^0+\boldsymbol\delta$. The displacement of an element is the sum of its mean $\bar{\vect u}_e$, repeated at the eight nodes by a matrix $\vect T$, and a remainder. A translation should store no energy, since $\vect K^0\vect T=\vect 0$, but the rounded matrix assigns it
\begin{equation}
 \bar{\vect u}_e^{\mathsf T}\,\vect T^{\mathsf T}\boldsymbol\delta\,\vect T\,\bar{\vect u}_e=\eta\,|\bar{\vect u}_e|^2,\qquad \eta=-3.35\times10^{-8}
 \label{eq:eta}
\end{equation}
for a unit modulus and a Poisson's ratio of 0.3. Elements translate much more than they deform, so this term dominates the perturbation. If it changes only the size of the displacement field and not its shape, the equilibrium $\tilde{\vect K}\tilde{\vect u}=\vect f$ of the rounded operator gives a compliance $\tilde C$ that exceeds the exact value $C^*$ by
\begin{equation}
 \frac{\tilde C-C^*}{\tilde C}= |\eta|\,\frac{\sum_e E_e|\bar{\vect u}_e|^2}{C^*},
 \label{eq:loss}
\end{equation}
with $\bar{\vect u}_e$ taken from the exact solution. This is the apparent loss of stiffness. For a part under a given load, the sum in Eq.~\eqref{eq:loss} is proportional to the number $n$ of voxels along a side and the compliance to $1/n$, so the loss grows with $n^2$. TOF3D had measured a growth of about $n^{1.9}$ between two small grids \citep{Pedrini2026TOF3D}.

TOFWeb3D evaluates the difference form instead,
\begin{equation}
\vect{y}_a = \sum_{e \ni a} E_e \sum_{b \in e,\, b \ne a} \vect{K}^{0}_{ab}\,(\vect{u}_b - \vect{u}_a),
\label{eq:diffform}
\end{equation}
which equals Eq.~\eqref{eq:matvec} for an exact $\vect K^0$ and removes the translation before the multiplication. The preprint of TOF3D used this form for topology optimization and tested its sensitivities against finite differences \citep{Pedrini2026TOF3D}; parts-sim uses it as well \citep{PartsSim}. Rigid rotations remain, with an energy of $-3.7\times10^{-9}$ for a unit rotation, about one ninth of $\eta$. This remainder matters where elements rotate much more than they deform, as in slender beams.

\subsection{Multigrid preconditioner}\label{sec:multigrid}

The CG method is preconditioned by one geometric multigrid V-cycle \citep{Amir2014}. Each level halves the number of elements per direction, with at most six levels. Empty voxels are therefore added around the part until every side can be halved often enough, and the result is called the padded grid. The prolongation $\vect I_l$ from level $l+1$ to level $l$ is trilinear, and the coarse operators are Galerkin products with the fixed degrees of freedom eliminated,
\begin{equation}
\vect{A}_{l+1} = \tilde{\vect{I}}_l^{\mathsf{T}}\,\vect{A}_l\,\tilde{\vect{I}}_l, \qquad \tilde{\vect{I}}_l = \vect{M}_l \vect{I}_l ,
\label{eq:galerkin}
\end{equation}
where $\vect{M}_l$ is the diagonal mask of the free degrees of freedom of level $l$. Each coarse operator is stored as 27 blocks of $3\times3$ entries per node and is rebuilt on the GPU in every design step.

The smoother is a Jacobi iteration scaled by row sums \citep{Baker2011Smoothers},
\begin{equation}
 \vect z\leftarrow\vect z+\omega_k\vect D^{-1}(\vect r-\vect A\vect z),\qquad D_{ii}\ge\sum_j|A_{ij}|,
 \label{eq:smoother}
\end{equation}
where $\vect z$ approximates the solution of $\vect A\vect z=\vect r$ on a level, $\omega_k$ is the weight of sweep $k$ and the diagonal matrix $\vect D$ bounds the row sums, so the eigenvalues of $\vect D^{-1}\vect A$ are at most one. The V-cycle applies one sweep with $\omega=1.7$ before the coarse correction and one after it. The coarsest level would normally be factorized, which in a browser means a transfer to the central processor in every cycle. It receives 30 sweeps on the GPU instead, whose weights $\omega_k$ are the inverse roots of the Chebyshev polynomial of degree 30 on $[0.003,1]$. The lower end, 0.003, was chosen rather than estimated from the operator. The 30 sweeps reduce every error component of the interval by a factor of at least 13, and the components below it are left to the CG iteration.

\subsection{Sensitivity and update}\label{sec:update}
Let $q_e=\vect u_e^{\mathsf T}\vect K^0\vect u_e$ be the energy of element $e$ at unit modulus, with $\vect u_e$ the displacements of its eight nodes after that of one corner is subtracted from all. The filtered compliance logged by the optimizer is $C_{\rm opt}=\sum_eE_eq_e$, and the sensitivity on $D$ is
\begin{equation}
 g_e=-p(E_0-E_{\min})\tilde x_e^{p-1}q_e ,
 \label{eq:sens}
\end{equation}
with the weighted sum over the load cases when there are several, and $g_e=0$ on $S$. With $\vect H$ the matrix of the weights of Eq.~\eqref{eq:filter} and $\vect 1_D$ a vector with ones on $D$ and zeros on $S$, each free element $j$ is updated by
\begin{equation}
 \begin{aligned} G_j&=-\frac{(\vect H^{\mathsf T}\vect g)_j}
 {(\vect H^{\mathsf T}\vect 1_D)_j},\\
 x_j^+&=\operatorname{clip}_{[0,1]\cap[x_j-0.2,\,x_j+0.2]}\!
 \left(x_j\sqrt{(G_j)_+/\lambda}\right),\end{aligned}
 \label{eq:oc}
\end{equation}
where the multiplier $\lambda$ satisfies the volume constraint and 0.2 is the move limit. Bisection would read one sum back per trial, so seven rounds of 32 candidate values narrow $\lambda$ on the GPU instead. The scheme follows \citet{Andreassen2011}, whose denominator is the derivative of the filtered volume, here of the free elements only, whereas Eq.~\eqref{eq:problem} constrains the design variables. A design that the update no longer changes therefore satisfies the first-order optimality conditions for the filtered volume, and those of Eq.~\eqref{eq:problem} only approximately. The two constraints differ near the boundary of $\Omega$ and next to passive elements. Both choices were tested on two structural parts. With the constraint on the filtered densities instead, the compliance of the binary designs rose by 0.2 and 0.3\%; with the derivative of Eq.~\eqref{eq:problem}, which is one for every free element, it changed by less than 0.04\% (Section~S4.1).

\begin{figure*}[t]
\centering
{\fontfamily{phv}\selectfont\input{architecture.tex}}
\caption{Architecture of TOFWeb3D. Everything inside the frame runs in one browser tab. Dashed arrow: fields read between the stages of a coarse-start run and to draw the part. Drawn with the assistance of generative AI tools and checked by the authors.}\label{fig:flow}
\end{figure*}
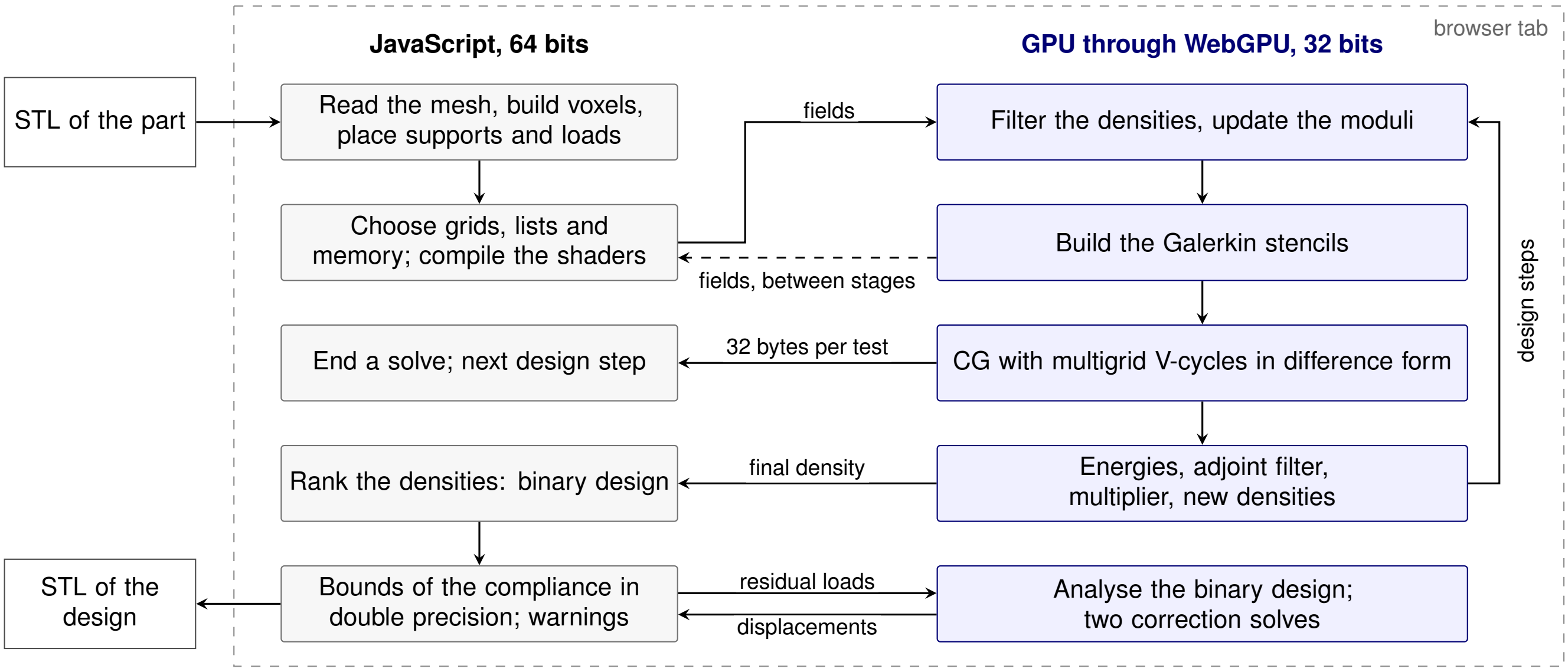

\subsection{Single-grid and coarse-start runs}\label{sec:schedule}

Every run starts from a uniform density in $D$ that meets the volume constraint. A single-grid run performs 60 design steps on the target grid and solves every linear system to a relative residual of $10^{-3}$. A coarse-start run begins with 40 design steps on voxels twice as large, interpolates densities and displacements linearly to the target grid and performs 30 further steps there. The filter radius is the same number of voxels on every grid. Parts with more than one million active voxels first receive 40 steps on voxels four times as large. A coarse voxel is active if at least half of its volume belongs to $\Omega$ or if it carries a support or a load, and parts too small or too thin for such voxels skip the coarse grid.

Two further savings apply to coarse-start runs. The linear systems are solved to $3\times10^{-2}$ until the last five steps, which use $10^{-3}$; the page does the same in its single-grid option. On the target grid, voxels with a filtered density below $10^{-2}$ leave the analysis, unless they lie next to a denser voxel or touch a loaded node, and return for the last four steps. The two kinds of run are called schedules below. The page uses the coarse start by default. The single grid is the baseline of the accuracy study.

\subsection{Check of the compliance on the device}\label{sec:selfcheck}

The page checks the compliance of every binary design in double precision, because the residual recorded by CG can hide an error. CG updates this residual by recurrence, so it refers to the rounded operator and drifts away from the true residual $\vect f-\vect K\vect u$, evaluated from the displacement itself. For the check, the GPU solves the system and then solves twice more, each time for the error that remains; these two solutions are called corrections. JavaScript, which computes in double precision, combines the three displacements into two bounds of the compliance. The lower bound is proven and the upper one rests on an assumption. Each displacement $\vect v$ gives the lower bound
\begin{equation}
 C^*\ge L(\vect v)=\frac{(\vect f^{\mathsf T}\vect v)^2}{\vect v^{\mathsf T}\vect K\vect v}
\label{eq:bound}
\end{equation}
by the Cauchy--Schwarz inequality. With $L_1$ from the first solve and $L_2\le L_3$ from the best combinations with one and two corrections, the exact compliance satisfies
\begin{equation}
 L_3\le C^*\le 2L_2-L_1 ,
\label{eq:bracket}
\end{equation}
if the first correction at least halves the error of the compliance, which the second correction can disprove but not prove. The design is accepted if both corrections met the tolerance and $L_3$ is at most the upper bound; otherwise the page warns the user. The page also warns when the bounds are more than 1\% apart. \ref{app:check} gives the algorithm and the proofs.

The ingredients of the check are known: \citet{Goddeke2008} refined single-precision GPU solutions in double precision on the central processor, and the upper bound is that of a hierarchical error estimate \citep{Hain2019}. Here the bounds decide, inside the page, whether the compliance of a binary design is accepted.

\section{Software}\label{sec:impl}

\subsection{Architecture and data flow}\label{sec:flow}

The whole computation takes place in one browser tab (Fig.~\ref{fig:flow}). JavaScript reads the surface mesh, builds the voxel model and takes the scalar decisions, such as the end of a linear solve. The large arrays are created on the GPU and stay there during the optimization: moduli, densities, displacements, multigrid operators, filter and update. In a single-grid run, each test of the residual and each design step return 32 bytes to JavaScript, and the optimizer reads only the final density field. A coarse-start run also reads fields between its stages: densities and displacements at each change of grid and the densities at each choice of the active voxels. With one load case and two coarse grids these are nine reads, which took 14~ms of a run of 16~s (Section~S4.3). The public page also reads the densities at intervals, to draw the part as it changes (Section~\ref{sec:res-parts}).

The numerical core is a set of JavaScript modules that generate and schedule the compute kernels, the WGSL programs that run on the GPU, without external libraries. A rewritten version of the kernel of the element product, kept with the replication records, is used only in Section~\ref{sec:res-cost}. The same modules run in Node.js, which executes JavaScript outside a browser and uses here the WebGPU implementation of Chrome. This gives a test bench for the browser and lets other programs call the solver, as in the example of the \texttt{README.md}. Table~\ref{tab:software} summarizes the software.

Generative AI tools (Claude Opus 5.5 and 5.6, Anthropic; Gemini 4 Neon, Google; GPT-6.3 Astra in Codex, OpenAI) assisted with the code, the analysis scripts, the examples and some of the runs. The results were checked against double-precision solutions and two independent codes.

\begin{table}[t]
\caption{Software summary.}\label{tab:software}
\centering\footnotesize
\begin{tabular*}{\columnwidth}{@{\extracolsep{\fill}}ll@{}}
\toprule
Item & Description \\
\midrule
Page & \url{https://tofweb3d.vercel.app} \\
Languages & JavaScript modules and WGSL \\
Requirement & A browser with WebGPU, or Node.js \\
 & with the \texttt{webgpu} package 0.6.2 \\
Input & STL surface mesh (page); \\
 & voxel model in the format of \XL{} \\
Output & Binary design in the same formats; \\
 & density field and history (Node.js) \\
Version & 0.1.0 \\
Licence & MIT \\
\bottomrule
\end{tabular*}
\end{table}

\subsection{What WebGPU requires of the solver}\label{sec:bindings}

\paragraph{Memory per binding} Each coarse node stores 27 blocks of nine 32-bit values, or 972 bytes. On a padded grid of $N$ voxels the first coarse level has about $N/8$ nodes, so its stencil occupies about $972N/8$ bytes and is the largest array of the solver. Splitting the 27 blocks by their three offsets along the first axis gives three arrays of 324 bytes per node, and a binding of $B$ bytes then admits
\begin{equation}
 N\lesssim\frac{8B}{324}
 \label{eq:binding}
\end{equation}
voxels instead of $8B/972$. With the 128~MiB that every implementation guarantees, the limit rises from 1.1 to 3.3 million voxels.

\begin{figure*}[t]
\centering
\includegraphics[width=.83\textwidth]{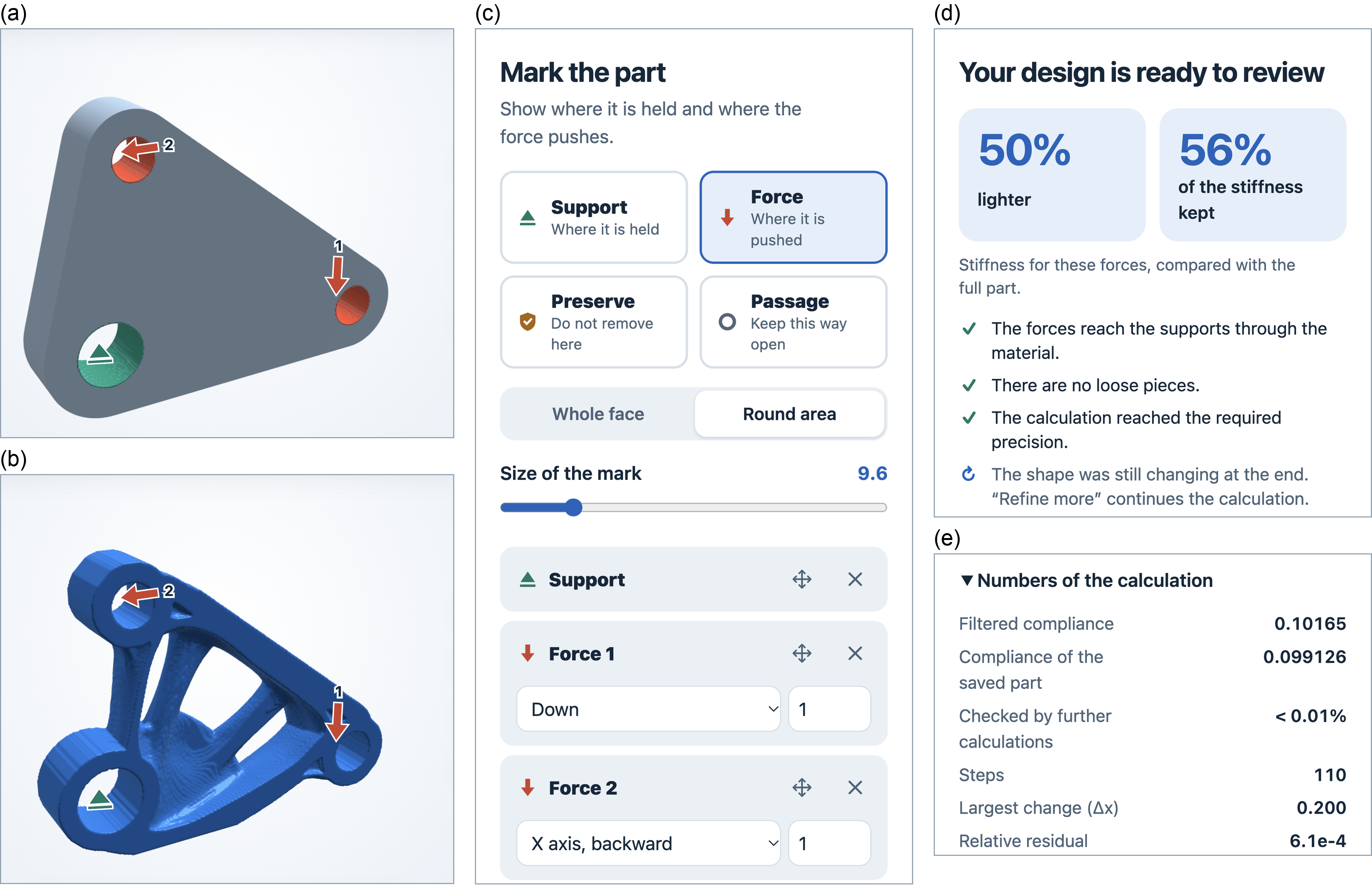}
\caption{Page with an imported part of 3.8 million active voxels. (a) Support (green) and two loads (red). (b) Binary design. (c), (d) Panels. (e) Numbers of the run; third line: distance between the bounds of the check. On the M4, with the part already open and marked, it took 52~s from the click to this result.}\label{fig:app}
\end{figure*}

\paragraph{Total memory} The buffers of a single-grid run sum to 324--353 bytes per padded voxel over the 35 grids measured (Section~S2.11), and those of a coarse-start run to 376--417 bytes. A grid of 10 million padded voxels thus needs up to 3.5~GB on a single grid and 4.2~GB with a coarse start. On a laptop with 8~GB and bindings of up to 2~GiB, such as the Dell of Section~\ref{sec:protocol}, the total memory therefore sets the limit before the binding does. On a device that offers only the guaranteed 128~MiB, the binding does.

\paragraph{Active lists} Imported parts fill only a fraction of their bounding box. The kernels visit a list of nodes or voxels instead of the whole grid. A node of a coarse level is listed if a listed node of the finer level interpolates from it. The lists reduce the work, whereas the arrays keep the size of the padded grid.

\paragraph{Readback} Reading a scalar forces JavaScript to wait for the GPU. The CG scalars therefore stay on the GPU, several iterations are sent to it in one batch of commands (a command buffer), and the residual is tested only every two iterations. Rarer tests would let the solver run past its tolerance: with a test every five or ten iterations, the runs of 23 test files on a dedicated card took medians of 9 and 34\% longer (Section~S4.3). A solve also tests the residual before its first iteration, so a design step whose previous displacement already meets the tolerance skips the iterations.

\paragraph{Display and compilation} An integrated GPU also draws the screen, and the operating system can interrupt a command buffer that occupies it for too long. The work is therefore submitted in small groups of iterations. The grid dimensions are constants of the GPU programs (shaders), which the browser compiles for each new grid. The page starts the compilation when a part is opened, before the user has finished marking it.

\subsection{From an imported part to a design}\label{sec:import}

The page guides the user through three steps: choosing a part, marking supports and loads, and inspecting the result (Fig.~\ref{fig:app}). A part is an STL file, a surface mesh of up to one million triangles, or one of seven small prepared examples. The page converts the mesh to voxels, with 48 to 384 voxels along the longest side. A voxel is solid when its centre lies inside the surface, which is tested by counting signed crossings along lines of voxel centres, so overlapping bodies are united and cavities are preserved.

Supports, loads and regions to preserve are marked on the displayed part, on a whole face or on a round area, and each mark can be dragged. A load distributes its resultant uniformly over the marked faces, and several loads act together or one at a time. Material close to supports and loads joins the passive set, two voxels thick by default. This layer keeps the seats of bolts and pins, which connect the optimized part to its neighbours.

At export the page keeps the preserved voxels and the free voxels with the highest filtered densities, up to the prescribed volume. They are taken from the field of the last linear solve; the design update that follows it is not used. This binary design is analysed again and checked. The page reports the material saved and the stiffness retained, the compliance of the full part divided by that of the design. It warns the user if the check fails or leaves its bounds more than 1\% apart, if the last solve missed its tolerance, if a loaded node has no path of solid voxels to a support, if loose material remains or if the largest density change of the last step, $\Delta x$, exceeded 0.05. The STL file contains a smoothed surface, and the smoothing leaves the centre of every solid voxel inside it and that of every void voxel outside.

\section{Results and discussion}\label{sec:results}

\begin{figure*}[t]
\centering
\includegraphics[width=.90\textwidth]{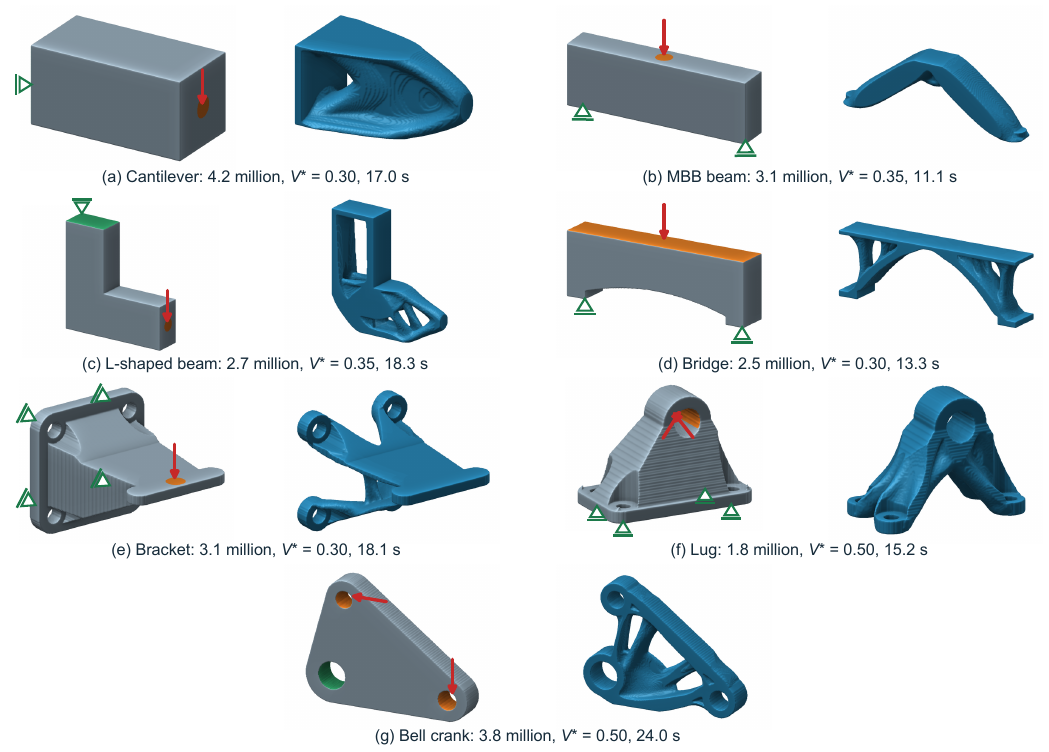}
\caption{Structural parts optimized with TOFWeb3D: design domain and binary design. Green: supports; orange surfaces and red arrows: loads. Numbers: active voxels, volume fraction and median time of three coarse-start runs in the measurement page, Chrome on the M4.}\label{fig:parts}
\end{figure*}

\subsection{Test problems, devices and measures}\label{sec:protocol}

Two sets of problems were used. The first consists of seven static structural parts whose supports, load seats and bolt holes are preserved (Fig.~\ref{fig:parts}): a cantilever, a beam on two supports of the Messerschmitt--B\"olkow--Blohm (MBB) type, an L-shaped beam, a bridge, a wall bracket with four bolts, a lug with four bolts and two load cases, and a bell crank with three bores imported from an STL file. The geometry of the other six comes from formulas and is evaluated again on each grid, so finer voxels also describe it better. All seven ran in a measurement page, which calls the same optimizer and the same check as the public page. The bell crank, one of the prepared examples of the page, was also taken through the page itself, from its STL file with its prepared marks to the checked design.

The second set measures accuracy and agreement on irregular geometry. It consists of 27 voxel domains with 25,279 to 593,403 active voxels, drawn at random from the closed meshes of the collection Thingi10K \citep{Zhou2016Thingi10Kdata}, with $V^*=0.40$. They come from 21 models, so some files are variants of the same part. Their supports and loads are also random and nothing around them is preserved, so their designs serve only as tests. Of the 30 files drawn, three were discarded because \XL{}, the reference code, gave no valid design for them; in two of these TOFWeb3D also left loaded nodes without material. The run of \XL{} failed on one of the 27 files as well, although its exported design looked valid, so the comparisons with its designs cover 26 files. Section~S1.2 gives the rules of selection, and the files keep the numbers of that collection.

Table~\ref{tab:devices} lists the devices, among them two laptops, called the M4 and the Dell below. Three groups of runs were made in Chrome: the structural parts of Table~\ref{tab:parts}, the comparisons with the browser projects, except for the runs of TOFWeb3D with 300 steps, and the 27 files on the Dell. The same modules ran in Node.js for the times of the 27 files on the M4, the comparisons with CUDA and with PyTopo3D \citep{Kim2025PyTopo3D}, an open Python code, the refined and coarser grids, the volume fractions and the runs continued beyond the standard number of steps. In the refined grids each voxel of a test file is divided into $2^3$ or $3^3$. Table~S2 lists the environment of each study, and Section~\ref{sec:res-cost} compares Chrome with Node.js.

The other browser projects ran in alternation with TOFWeb3D, each on a problem of its own page or, for parts-sim, on the cantilever of Fig.~\ref{fig:parts}; the SIMP projects had the same filter radius and number of steps as TOFWeb3D. For the cost against CUDA, TOFWeb3D and TOF3D solved the same two cantilever fields, the full part and a design with 30\% of the material, on the same card, to the same tolerance and in both orders.

Times start when the optimizer is created and end after the last design update. They include the compilation of the shaders and exclude the reading of the file, the check and the export. On the 27 files and on the structural parts each time is the median of three runs, which gave identical designs on the same device.

Two binary designs $\mathcal A$ and $\mathcal B$ are compared by
\begin{equation}
 R=\frac{C_{\rm XL}(\mathcal A)}{C_{\rm XL}(\mathcal B)},\qquad
 J=\frac{|\mathcal A\cap\mathcal B|}{|\mathcal A\cup\mathcal B|},\label{eq:ratio}
\end{equation}
where $C_{\rm XL}$ is the compliance computed by \XL{} in double precision for the solid voxels alone. The error of a run is the relative difference between the filtered compliance of its final field, that of the last linear solve, and a double-precision solution of the same field to a residual of at most $10^{-10}$. The protocol of each study was written before its runs and is archived with the code; some runs were added after the first results, and the protocol marks them as such. Failures are reported, as recommended by \citet{Sigmund2022}.

\begin{table}[t]
\caption{Devices and browsers tested. Default: WebGPU available without a change of settings. Accuracy: largest error of the filtered compliance on the final fields of the 27 files against double precision.}\label{tab:devices}
\centering\footnotesize\setlength{\tabcolsep}{2.5pt}
\begin{tabular*}{\columnwidth}{@{\extracolsep{\fill}}lllll@{}}
\toprule
GPU or device & System & Program & Default & Accuracy \\
\midrule
Intel HD 620 & Windows 10 & Chrome 159 & Yes & 0.007\% \\
Intel UHD 770 & Windows 11 & Chrome 159 & Yes & 0.007\% \\
Apple M4 & macOS 27 & Chrome 159 & Yes & As Node.js$^{\rm a}$ \\
 &  & Safari 27.3 & Yes & 0.007\% \\
 &  & Node.js 26 & -- & 0.007\% \\
NVIDIA RTX 3060 & Ubuntu 24.04 & Firefox 161 & No & 0.007\% \\
 &  & Node.js 22 & -- & 0.007\% \\
NVIDIA RTX A4500 & Windows 11 & Chrome 159 & Yes$^{\rm b}$ & 0.007\% \\
iPhone 13 Pro & iOS 27 & Safari & Yes & Two examples$^{\rm c}$ \\
\bottomrule
\end{tabular*}
\par\smallskip\raggedright The Intel laptop is a Dell Inspiron 5566 with a Core i7-7500U and 8~GB; the M4 is a MacBook Air with 16~GB; the RTX~3060 is in a computer with a Core i5-13500 and 32~GB, the UHD~770 and the A4500 in one with a Core i9-13900K. The GPUs of Intel and Apple are integrated. $^{\rm a}$Same filtered compliance as in Node.js in the 27 single-grid runs. $^{\rm b}$Chosen by a command-line switch, because Chrome takes the integrated GPU of this computer by itself. $^{\rm c}$One voxel exchanged with each design of the M4 (Section~\ref{sec:res-parts}).\par
\end{table}

\subsection{Structural parts with millions of voxels}\label{sec:res-parts}

A recent laptop handles structural parts with millions of voxels (Fig.~\ref{fig:parts} and Table~\ref{tab:parts}). On the seven parts, with 1.8 to 4.2 million active voxels, the 110 design steps of the coarse start took 11 to 24~s and the 60 steps of the single grid 35 to 94~s. The check took 0.7 to 1.0 times as long as the coarse-start run, because it needs three solutions on the GPU and five products in JavaScript. A finer grid of the lug, with 6.0 million active voxels, took 46~s with the coarse start. The three runs of a case differed by up to 28\% of their median for the bell crank and 17\% for the other parts (Table~S11).

\begin{table*}[t]
\caption{Structural parts in Chrome on the M4, medians of three runs: 110 design steps with the coarse start, 60 on the single grid. $n_a$: active voxels in millions; check and stiffness: coarse-start design, the stiffness relative to the full part; $\Delta C$: its compliance relative to the single-grid design.}\label{tab:parts}
\centering\footnotesize
\begin{tabular*}{\textwidth}{@{\extracolsep{\fill}}llrrrrrrr@{}}
\toprule
 & & & & \multicolumn{2}{c}{Time (s)} & Check & Stiffness & $\Delta C$ \\ \cmidrule(lr){5-6}
Part & Padded grid & $n_a$ & $V^*$ & Coarse start & Single grid & (s) & (\%) & (\%) \\
\midrule
Cantilever & 256$\times$128$\times$128 & 4.19 & 0.30 & 17.0 & 75.4 & 17.5 & 42 & $-$2.9 \\
MBB beam & 384$\times$128$\times$64 & 3.15 & 0.35 & 11.1 & 34.9 & 11.1 & 63 & $-$0.1 \\
L-shaped beam & 256$\times$256$\times$64 & 2.72 & 0.35 & 18.3 & 94.1 & 12.3 & 53 & $-$4.2 \\
Bridge & 384$\times$128$\times$64 & 2.52 & 0.30 & 13.3 & 54.0 & 9.9 & 41 & $-$4.7 \\
Bracket & 256$\times$192$\times$192 & 3.13 & 0.30 & 18.1 & 80.0 & 15.1 & 65 & $-$0.6 \\
Lug & 224$\times$160$\times$128 & 1.78 & 0.50 & 15.2 & 45.3 & 14.0 & 86 & $-$0.3 \\
Bell crank & 384$\times$288$\times$64 & 3.82 & 0.50 & 24.0 & 90.2 & 16.0 & 56 & $-$3.3 \\
Lug, finer grid & 336$\times$240$\times$192 & 6.00 & 0.50 & 46.3 & 177.4 & 56.5 & 85 & $-$0.5 \\
\bottomrule
\end{tabular*}
\end{table*}

The page itself delivers such a design in about one minute. For the bell crank with 384 voxels along its longest side, the finest level offered, the checked design appeared 52~s after the click that starts the optimization (median of three runs with identical designs). In an earlier session the same run had taken 62 to 69~s, for a cause that was not isolated. The part was already open and marked, and the page was served by the same computer. The marks of the page preserve slightly more material than those of Table~\ref{tab:parts}, so the two designs differ. The optimizer took 56\% of this time and the check 36\%; the voxel model and the final surface took the rest (Section~S4.1). Drawing the part while it changes accounts for 20\% of the time of the optimizer and does not change the design.

Every design kept its loads connected and passed the check of the compliance, but none had converged. The largest density change of the last step was 0.14 to 0.20, above the warning level of 0.05, although only 144 to 3,757 voxels of each design still changed by more than 0.05 (Section~S4.1). These are stiffness designs under illustrative loads, and their strength still has to be verified.

\begin{figure*}[t]
\centering
\includegraphics[width=.91\textwidth]{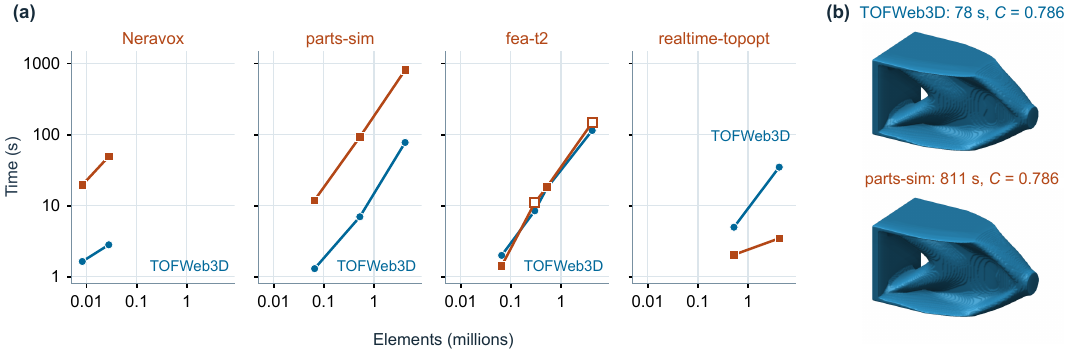}
\caption{TOFWeb3D and the other browser projects, Chrome on the M4. (a) Time; circles: TOFWeb3D; squares: the other project; open squares: load detached from the support. (b) Binary designs of the cantilever of $256\times128\times128$ elements.}\label{fig:browser}
\end{figure*}

The coarse start was faster and gave stiffer designs on these parts. It was 3.0 to 5.1 times faster than the single grid, and the compliance of its binary designs was 0.1 to 4.7\% lower. Its larger number of steps explains only part of this advantage: against the single grid continued to 200 steps, the coarse start remained stiffer in seven of the eight cases, by up to 2.7\% (Table~S12).

The advantage is specific to these parts and grids. On coarser grids, with voxels two or three times as large, the coarse start gave the less stiff design in two of the seven parts (Table~S14). In the test files refined by two or three, it did so on six of the seven grids where both designs remained connected to their loads (Table~S9). On the 27 files at their original size the median loss was 0.37\%. It reached 5.2\% in variants of one thin-walled part, and 6.4\% on a refined grid of one of them, because the coarse start kept the layout found on the larger voxels. The single grid should therefore be preferred for thin walls (Section~S2.9).

The page also ran on the Dell and on a telephone. On the Dell the 27 files took a median of 53.0~s on a single grid and 21.1~s with a coarse start (Table~S7); on both laptops the coarse start took less than half the time of the single grid in 24 of the 27 files. From the click to the checked design, the seven prepared examples, with 64 or 96 voxels along the longest side, took 6.5 to 21.2~s, and the bell crank with 192 voxels along that side, 0.48 million of them active, a median of 53~s. On an iPhone 13 Pro two examples gave designs that differed from those of Chrome on the M4 in the place of a single voxel (Section~S4.3).

The geometry stays on the user's computer. A local copy of the page made 11 requests, of 250~kB in all, when it opened, and none while a part from the disk was imported, marked, optimized, checked and saved.

\subsection{Comparison with the other browser projects}\label{sec:res-browser}

\begin{table*}[t]
\caption{TOFWeb3D and the other browser projects on the same problems, Chrome on the M4: total time (median of three runs; one run on 4.2 million elements and with 300 steps) and compliance of the binary designs or of the final field$^{\rm a}$. TOFWeb3D ran on a single grid, except against realtime-topopt.}\label{tab:browser}
\centering\footnotesize
\begin{tabular*}{\textwidth}{@{\extracolsep{\fill}}llrrrrr@{}}
\toprule
 & & & \multicolumn{2}{c}{Time (s)} & \multicolumn{2}{c}{Compliance} \\ \cmidrule(lr){4-5}\cmidrule(lr){6-7}
Project & Elements & Steps & Project & TOFWeb3D & Project & TOFWeb3D \\
\midrule
Neravox$^{\rm a}$ & $32\times16\times16$ & 72 & 19.6 & 1.6 & 8.621 & 8.649 \\
 & $48\times24\times24$ & 72 & 49.3 & 2.8 & 5.209 & 5.224 \\
\addlinespace[2pt]
parts-sim & $64\times32\times32$ & 40 & 12.0 & 1.3 & 3.095 & 3.094 \\
 & $128\times64\times64$ & 40 & 92.8 & 7.0 & 1.553 & 1.552 \\
 & $256\times128\times128$ & 40 & 811 & 77.7 & 0.786 & 0.786 \\
\addlinespace[2pt]
fea-t2 & $64\times32\times32$ & 60 & 1.4 & 2.0 & 3.138 & 2.979 \\
 & $200\times60\times25$ & 60 & 11.0 & 8.5 & --$^{\rm c}$ & 12.183 \\
 & $128\times64\times64$ & 60 & 18.4 & 17.7 & 2.856 & 1.461 \\
 & $256\times128\times128$ & 60 & 148 & 114 & --$^{\rm c}$ & 0.739 \\
 & $64\times32\times32$ & 300 & 8.6 & --$^{\rm d}$ & 2.697 & 2.959 \\
 & $200\times60\times25$ & 300 & 51.9 & --$^{\rm d}$ & 25.172 & 12.085 \\
 & $128\times64\times64$ & 300 & 123 & --$^{\rm d}$ & 1.393 & 1.447 \\
\addlinespace[2pt]
realtime-topopt & $128\times64\times64$ & -- & 2.0$^{\rm b}$ & 5.0$^{\rm b}$ & -- & -- \\
 & $256\times128\times128$ & -- & 3.5$^{\rm b}$ & 34.9$^{\rm b}$ & -- & -- \\
\bottomrule
\end{tabular*}
\par\smallskip\raggedright --: not applicable or not available. The two binary designs of a row have equal numbers of voxels, and the ratios in the text come from times that were not rounded. With the residual of $10^{-5}$ that parts-sim uses, stricter than that of the page, the ratios of its three rows fall to 5 to 6 (Table~S23). The runs belong to another session than those of Table~\ref{tab:parts}, in which the same grid took less time per iteration (Section~S4.4). $^{\rm a}$Final density field, $E_{\min}=10^{-6}$. $^{\rm b}$Time until the objective of the project stayed within 1\% of its last value, and complete coarse-start run of TOFWeb3D. $^{\rm c}$Load detached from the support. $^{\rm d}$Made in Node.js, so its time is not compared. The cantilevers of the projects differ in load, preserved material and filter radius (Section~S4.4), so rows of different projects are not comparable.\par
\end{table*}

TOFWeb3D was faster than the two projects whose designs had almost the same stiffness (Fig.~\ref{fig:browser} and Table~\ref{tab:browser}). It was 12 and 17 times faster than Neravox on the two grids of its page. The projection of that project, a step that sharpens the densities and is on by default, was switched off. The solver of Neravox, CG with a Jacobi preconditioner, stopped at its limit of 2,000 iterations in every step observed, with recorded residuals of up to 0.46, whereas the multigrid solver of TOFWeb3D needed a mean of 20 iterations on the larger grid. The final fields of Neravox were 0.3\% less compliant and held 0.2\% more material.

Against parts-sim, on three grids of the same cantilever, TOFWeb3D was 9 to 13 times faster, and the compliances of the binary designs differed by less than 0.1\%. With a recorded residual of $10^{-5}$, the value that parts-sim requires of the true residual, TOFWeb3D remained 5 to 6 times faster. The designs were equally stiff although parts-sim corrects its solution in double precision and uses another element and minimum modulus. Reading its code suggests other causes for the difference in time: in every step it builds the multigrid hierarchy, filters the densities and updates the design on the central processor.

The project fea-t2 took similar times, but its designs depended on the number of steps. With the 60 steps chosen for this study, its design left the load detached from the support on two of the four grids, the larger of them beyond the limit of 400,000 voxels of its page. With 300 steps in both codes, on the three smaller grids, every design of fea-t2 was connected. Its compliance was then 9 and 4\% lower than that of TOFWeb3D on two grids and 2.1 times as high on the third. The two codes also filter different quantities, sensitivities in fea-t2 and densities in TOFWeb3D. Table~S24 gives every run, also with the automatic plan of fea-t2.

The code realtime-topopt was faster and serves another purpose. On its scene with four supports, its objective settled in 2.0 and 3.5~s on the two grids tested, whereas a coarse-start run of TOFWeb3D took 2.4 and 10 times as long. It updates the design while the equilibrium is still being solved, whereas TOFWeb3D solves every step to a tolerance. Its page lacks an export of the design, so only the times were compared. Other functions of the projects are missing in TOFWeb3D, such as the STEP files and the other types of analysis of parts-sim and the projection of Neravox.

\subsection{What WebGPU costs}\label{sec:res-cost}

\begin{figure}[t]
\centering
\includegraphics[width=\columnwidth]{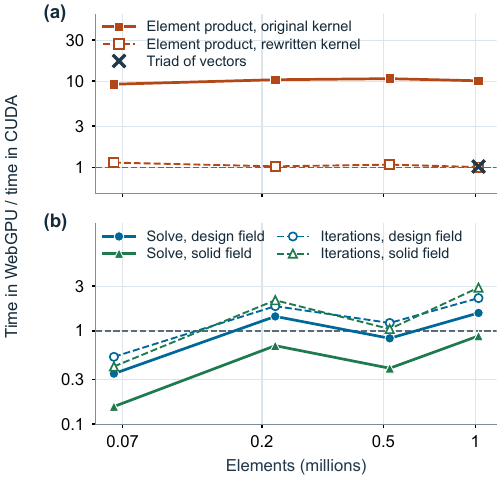}
\caption{Time in WebGPU, in Node.js, relative to CUDA on the same RTX~3060. (a) One element product and a triad, $\vect a=\vect b+s\,\vect c$. (b) Solves, construction of the preconditioner included, and their iterations, with the original kernel. Solid field: the full part; design field: a design with 30\% of the material. Dashed lines: equal times.}\label{fig:cost}
\end{figure}

Chrome added no measurable cost to the optimizer when the part was not drawn. On the M4, the 27 single-grid runs, made in turn in the two environments, took between 0.80 and 1.02 times as long in Chrome as in Node.js, with a median of 0.92, and every run ended at the same filtered compliance. In this test, two runs in the same environment differed by up to 15\%.

One element product took 9.2 to 10.7 times as long in TOFWeb3D as in TOF3D (Fig.~\ref{fig:cost}a). On grids of 65,536 to 1,024,000 elements the compliances of the two codes agreed within a relative difference of $10^{-6}$. Whole design steps were not compared, because TOF3D filters and updates the design on the central processor.

On this card, most of this ratio comes from the way in which the kernel is written, not from WebGPU. The original kernel of TOFWeb3D runs loops over the elements of a node and reads the element matrix from a buffer. In TOF3D the loops are unrolled when the kernel is compiled, and the entries of the matrix become constants. Rewritten in this way, the kernel of TOFWeb3D took 1.0 to 1.1 times as long as that of TOF3D (Table~S18). A triad of vectors, a simple kernel limited by the memory of the card, also took at most 2.4\% longer in WebGPU.

The ratio of the element products compares the same operation in both codes; that of the iterations also reflects two different solvers. On the largest grid, of 1.02 million elements, TOFWeb3D needed 1.6 to 2 times as many iterations, each 1.40 to 1.45 times as long, which gives 2.2 to 2.9 times the time (Fig.~\ref{fig:cost}b). With the rewritten kernel the same iterations took 0.8 to 1.0 times as long as in CUDA. These ratios depend on the implementation of TOF3D as well: in a profile, the products of its second level took 39\% of the time of its iterations, more than the 22\% of the finest level (Table~S20).

The ratios of the iterations hold on the largest grid only. TOF3D solves its coarsest level on the central processor, which took 6\% of the time of its iterations there and up to 87\% on the other grids. Over all grids, a complete solve took 0.15 to 1.55 times as long as in TOF3D.

The product is only part of the work, so the rewritten kernel shortened complete optimizations by less: by medians of 27 to 31\% on a single grid. With the coarse start, the default of the page, the median reduction was 22\% on the structural parts but only 8\% on the 27 files, which the protocol counts as no gain (Table~S19). The accuracy was kept. These runs came last, so the page and all the other times in this article use the original kernel.

\subsection{Accuracy in single precision}\label{sec:res-precision}

\begin{figure*}[t]
\centering
\includegraphics[width=.92\textwidth]{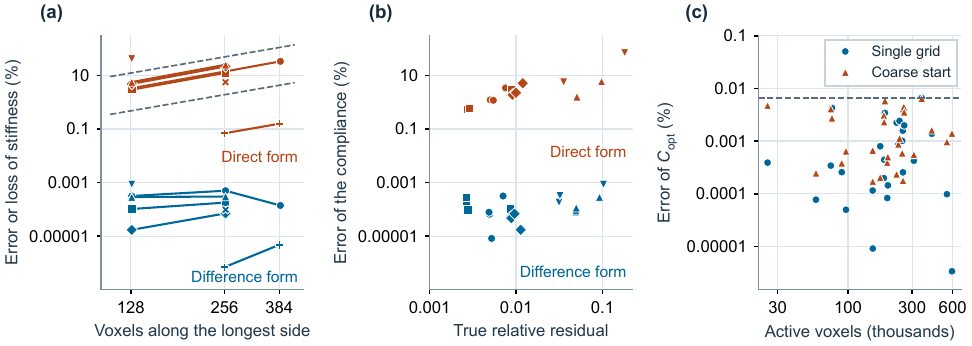}
\caption{Accuracy in single precision. (a) Error of the two forms at the first design step; one symbol per file, lines join its grids; dashed: slope 2. (b) Compliance error against true residual, 20 fields. (c) Error of the filtered compliance, 54 final fields, Chrome on the Dell; dashed: largest value.}\label{fig:accuracy}
\end{figure*}

In the browser, single precision changed the compliance of the final density fields by at most 0.007\%, with a median of 0.0007\%. These values refer to the 27 files with both schedules in Chrome on the Dell (Fig.~\ref{fig:accuracy}c). The other GPUs, Safari and Firefox gave the same maximum (Table~\ref{tab:devices}), and the designs of the other four overlapped those of the M4 by at least 0.998. The error grew with the grid but remained small: after 60 steps in Node.js it stayed below 0.02\% on up to 4.7 million active voxels, and that of the sensitivities below 0.024\% (Section~S2.1 and Table~S5).

This accuracy depends on the difference form. On 20 fields, from four design steps of five files, the direct form overestimated the compliance by 0.5 to 5.9\% in 19 fields and by 69\% in the uniform first field of the most flexible file. On a given part its error grew with the grid as Eq.~\eqref{eq:loss} predicts (Fig.~\ref{fig:accuracy}a). Halving the voxel size multiplied the apparent loss of stiffness by 4.26 to 4.53, slightly above the predicted factor of four. The equation also predicted the loss itself within 12\% in the 38 fields, of 60 tested, where it exceeded 0.1\% (Section~S2.1). A solution computed in double precision, except for the entries of $\vect K^0$ rounded to 32 bits, reproduced the error, so the rounding of this small matrix accounts for it.

The recorded residual would have hidden this error, because both forms met the tolerance in every field. The true relative residual was much larger, even with the difference form. It reached 0.10 on the 20 fields, up to 120 times the recorded value, and 0.25 on the refined grids, up to 283 times. Such a gap is expected in finite precision \citep{Strakos2002}. The compliance was hardly affected by it. With the difference form, the error of the work of the loads, $\vect f^{\mathsf T}\vect u$, stayed below 0.001\% in the solves started from zero displacement (Fig.~\ref{fig:accuracy}b) and below 0.01\% in the runs. The work of the loads depends on one component of the residual only, since $\vect f^{\mathsf T}(\vect u^*-\vect u)=\vect u^{*\mathsf T}(\vect f-\vect K\vect u)$ for the exact solution $\vect u^*$, and the residual was almost orthogonal to it.

On the 27 files the small errors of single solves stayed small throughout the optimization. When the 60 design steps of the single-grid runs were repeated in double precision, the filtered compliance stayed within 0.012\% at every step, and the binary designs overlapped by at least 0.999. \citet{HerreroPerez2021} kept the CG iteration in double precision to avoid convergence problems; here the recorded residual of every solve of the 27 files met its tolerance entirely in single precision.

\subsection{Check of the designs}\label{sec:res-check}

The check was compared with double-precision solutions, some of them built to defeat it. With the settings of the page, its minimum modulus of $10^{-4}$ included, it returned the double-precision compliance in every test. In its main set of 120 solutions, half of the first solves used the direct form, to start from wrong displacements (Section~S1.5). The checked compliance still differed from the double-precision value by at most $10^{-9}$\%, even where the direct form had caused an error of 50\% in the first solve. In Chrome, on the M4 and on the Dell, the 27 binary designs and the 27 final fields were all accepted with the same accuracy.

The check gave a warning whenever its bounds failed. The bounds enclosed the double-precision value, within a rounding allowance of $10^{-12}$, in all 331 solutions of density fields and binary designs of the test files. A further 75 solutions were designed to make the check fail, by solves stopped early, slender beams, the direct form in every solve and bars with a weak layer (Table~S6). Four of them escaped the bounds, and all four were rejected.

The distance between the bounds is a weaker test of the displacement than of the compliance. A large distance shows that the first displacement was inaccurate, even when the corrections have recovered the right compliance, so the page also warns above 1\%. A small distance does not prove it accurate, because the bounds do not change when the displacement is multiplied by a constant. In one beam solved with the direct form, the first compliance was 47\% too high, yet the bounds were only 0.30\% apart. With the difference form the largest such error was 1.3\%, in a bar with a weak layer of modulus $10^{-7}$, far below the minimum of the page (Table~S6). Comparing this compliance with the checked one would reveal such a case, a test that the page does not make yet.

\subsection{Agreement with established codes}\label{sec:res-codes}

\begin{figure*}[t]
\centering
\includegraphics[width=.91\textwidth]{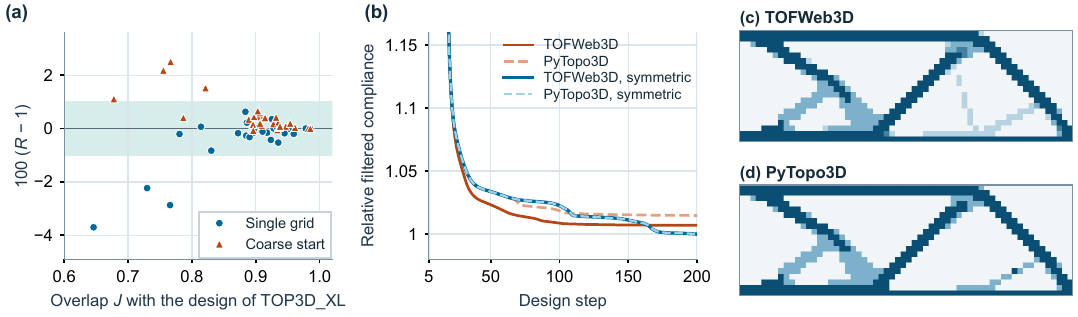}
\caption{Agreement with established codes. (a) Difference in compliance, $100(R-1)$, against overlap with the \XL{} design, 26 files; shading: $\pm1$\%. (b) Filtered compliance of the cantilever relative to the symmetric design of PyTopo3D at step 200. (c), (d) Its binary designs at step 60 without imposed symmetry; darker: more solid voxels through the thickness.}\label{fig:agreement}
\end{figure*}

Two codes in double precision served as references: \XL{}, run in Octave, and PyTopo3D, an open Python version of the code of \citet{Liu2014} with a sparse direct solver. Each was compared with TOFWeb3D under a common formulation, which tests the solver. \XL{} was then compared again with each code using its own formulation (Table~S3), which tests how far the designs agree.

With the same formulation TOFWeb3D followed \XL{} in 22 of the 26 files. For this test the solver of TOFWeb3D worked inside a separate program that follows \XL{} and updates the design in double precision (Section~S1.7). At every common step of these 22 files, its compliance stayed within 0.008\% of the value logged by \XL{}, and the final designs overlapped by at least 0.998. The other four agreed as well once the update of \XL{} was protected against square roots of negative values (Section~S2.6).

The comparison with PyTopo3D used a cantilever of $60\times20\times4$ voxels and a common problem (Section~S1.8). With symmetry imposed on both designs, the filtered compliances agreed within 0.02\% during 200 steps, and the binary designs were identical. Without it, small errors decide which layout is reached (Fig.~\ref{fig:agreement}b--d), and the two designs of step 60 were equally stiff although they overlapped by only 0.958 (Section~S2.7).

With each code using its own formulation, the designs were almost equally stiff. On a single grid, the median ratio $R$ against \XL{} was 0.9985, and 23 of the 26 files fell within $\pm1$\% (Fig.~\ref{fig:agreement}a and Table~S7); in the other three the designs of TOFWeb3D were stiffer, with a compliance 2.2 to 3.7\% lower. With the coarse start, the default of the page, the median was 1.0022 and 22 files fell within $\pm1$\%; in the other four the designs were 1.1 to 2.5\% more compliant. The layouts differed more, with a median overlap of 0.904 on a single grid, so close compliance does not imply the same layout.

\subsection{Volume fraction, binary design and voxel size}\label{sec:res-solid}

\begin{figure*}[t]
\centering
\includegraphics[width=.88\textwidth]{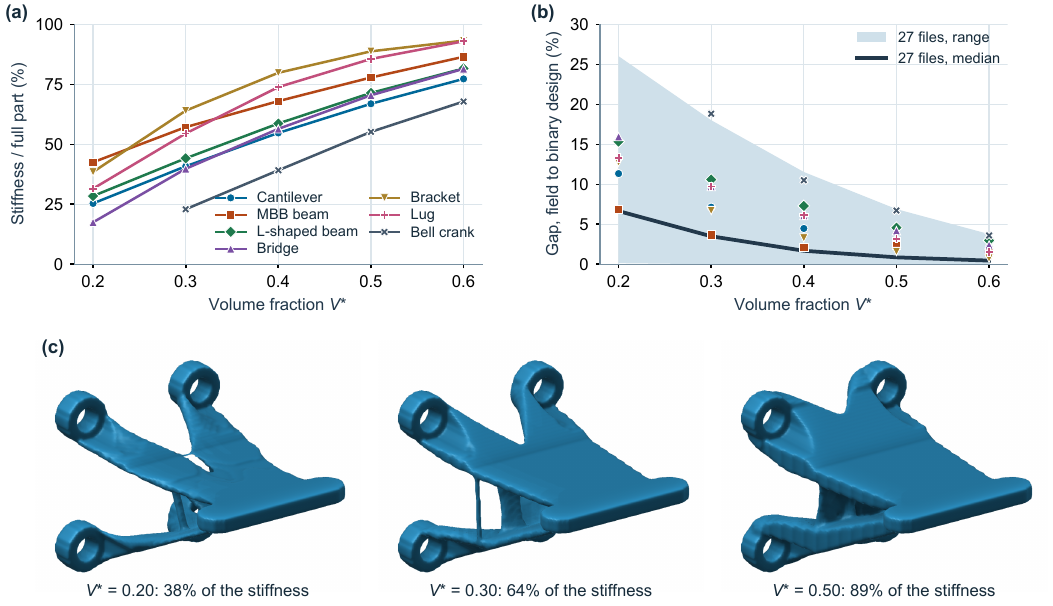}
\caption{Effect of the volume fraction. (a) Stiffness of the binary designs relative to the full part. (b) Gap between the filtered compliance and that of the binary design, in per cent of the former; symbols of (a). (c) The bracket at three volume fractions.}\label{fig:volume}
\end{figure*}

The 27 files and the structural parts, the latter on coarser grids, were optimized on a single grid with 20 to 60\% of the material. The volume fraction decides how much stiffness a design keeps (Fig.~\ref{fig:volume}a, c). With half of the material the structural parts retained 55 to 89\% of the stiffness of the full part, and with 30\% between 23 and 64\%. The preserved material sets a lower limit for the fraction. In the bell crank it occupies 17\% of the part, so a fraction of 0.20 left almost nothing for the connection between the bores, and this unusable design is omitted from the figure.

A binary design can also lose its connection to a load, even when every solve met its tolerance. This happened in one test file, 43149, at fractions of 0.20 and 0.30, which are excluded from the medians below, and at 0.40 on a refined grid. The page tests for this case and warns the user.

The compliance logged by the optimizer was too high, and in most cases the gap to the binary design grew as the design became lighter (Fig.~\ref{fig:volume}b). At $V^*=0.40$ the compliance of the binary design was lower than the optimizer reported in all 27 files, by a median of 1.7\% and up to 11.5\%. The median gap was 6.7\% at a fraction of 0.20 and 0.5\% at 0.60. The gap was larger in the seven structural parts: at the same fraction of 0.40 it was 2.1 to 10.5\%, with a median of 6.1\% (Tables~S15 and~S16).

\begin{figure*}[t]
\centering
\includegraphics[width=.86\textwidth]{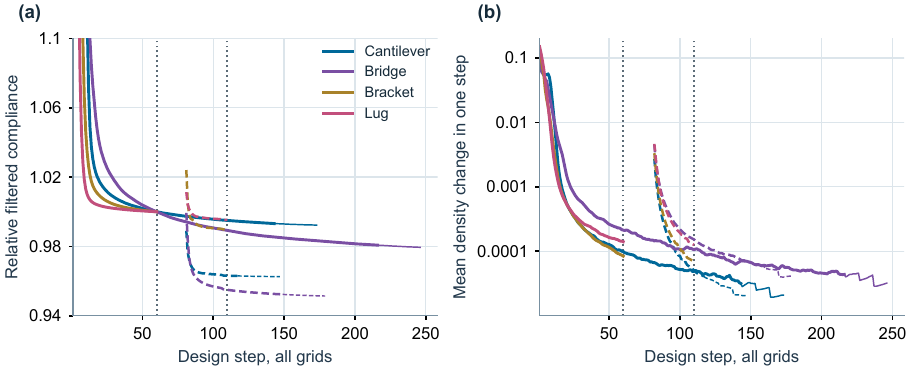}
\caption{Convergence of four structural parts, single grid (solid) and coarse start (dashed). (a) Filtered compliance relative to the single grid at step 60. (b) Mean density change of the free voxels per step. Thin lines: reduced move limit. Dotted lines: end of the standard schedules, at step 60 on the single grid and 110 with the coarse start.}\label{fig:convergence}
\end{figure*}

The gap comes from the penalization of intermediate densities. The filter leaves a layer of such densities at the boundary of the design, and SIMP gives them less stiffness than their volume would provide. When the same fields of the 27 files were analysed without penalization, the largest gap was $-$1.6\% instead of 11.5\%, and on three grids of the cantilever of Fig.~\ref{fig:agreement} $-$5.5\% instead of 27\% (Table~S8); the negative sign means a binary design slightly more flexible than its field. A larger filter radius thickens the layer and widens the gap. The gap also depends on the grid, because the radius is fixed in voxels: halving the voxel size of four structural parts divided it by 1.8 to 2.0. \citet{Jezek2026} found the same sign: the solids that they extracted from two optimized fields stored 10 to 18\% less strain energy than the fields. The stiffness of a design should therefore be computed on the binary design, as the page does.

The voxel grid itself adds a further error. Halving the voxel edge of the 27 binary designs, with supports and loads spread over the voxels that touch them, raised the compliance by a median of 2.2\% (range 1.0 to 8.8\%). This rise is a lower bound of the error, because the compliance rose further with voxels of one third of the original edge (Section~S2.8). The smoothed surface of the exported file acts in the opposite direction. On the bell crank with 0.14 million active voxels it lowered the compliance by 1.9 to 3.2\%, because it fills the re-entrant corners between voxels. These errors exceed by far those of the arithmetic, and they escape the check.

\subsection{Convergence and refinement}\label{sec:res-scale}

The structural parts were changing slowly when the fixed schedules ended, but had not converged (Fig.~\ref{fig:convergence} and Table~S11). Over the 16 runs of Table~\ref{tab:parts}, the largest mean density change of the free voxels in the last step, including those that stay at zero or one, was 0.00023, and at most 0.12\% of them changed by more than 0.05. The filtered compliance changed by at most 0.034\% in that step.

The cantilever and the bridge were carried further, until the filtered compliance fell by less than 0.05\% in ten steps, and then with a reduced move limit (Section~S4.1). This took 147 to 246 steps and lowered the compliance of the binary designs by a further 0.1 to 2.3\% (Table~S13). The reduced limit bounds $\Delta x$ by itself, so the evidence of convergence is the settled compliance. The coarse start remained stiffer at the end, by 2.3 and 3.0\%.

On the 27 files, 200 steps instead of 60 changed the compliance of the binary designs by at most 0.23\%. Other problems can need more steps: on the cantilever of Fig.~\ref{fig:agreement} it still fell by up to 3.7\%.

The number of CG iterations depended only weakly on the grid. Six of the 27 files were refined by two or three in each direction, up to 4.7 million active voxels and 16.7 million padded voxels. With eight times as many voxels the single-grid runs needed 0.96 to 1.35 times the iterations of the original grids.

\section{Limitations}\label{sec:checks}

Before a design is used, the engineer should verify four things: the accuracy of the compliance, the error of the voxel grid, the sensitivity of the layout to the schedule, and the integrity of the exported solid. The page verifies the first and, for the fourth, tests that every load is connected to a support and that no loose material remains. The second and the third need another run, with finer voxels or on a single grid.

\paragraph{Access} The availability of WebGPU varies with the system. In October 2026 Chrome enabled it by default on Windows and macOS and on part of the Android devices, but on Linux only for recent Intel and NVIDIA graphics; Firefox enabled it on Windows and on Macs with Apple processors, and Safari from version 26 \citep{WebGPUStatus}. Five GPUs were tested on the 27 files, and one telephone on two examples only. AMD graphics and Android telephones remain to be tested, and no test with engineers has been made.

\paragraph{Size and speed} The memory of the device limits the grid, at 324 to 417 bytes per padded voxel, and thin parts fill little of their bounding box. Millions of active voxels were optimized on the M4 only; the largest grid on the Dell had 0.59 million. On the dedicated NVIDIA card tested, the iterations of the CUDA code were faster in six of the eight cases with the original kernel and in three with the rewritten one.

\paragraph{Problems} The formulation is limited to linear elasticity and compliance under static loads. Inertial loads, balancing, yielding, fatigue, buckling and manufacturability must be assessed separately. The runs used a fixed number of design steps, after which $\Delta x$ still exceeded 0.05 in most of them; only two structural parts were carried to a stopping criterion. The error of the voxel size was measured with one rule for the supports and on grids of up to 0.6 million active voxels, not on the parts with millions. The filter radius is fixed in voxels, so members can become thinner on finer grids.

\paragraph{References} \XL{} was run in Octave instead of MATLAB, for which it was written, and TOF3D, the reference in CUDA, is a code of the present authors, so the ratios of the solves may differ against another GPU code. The browser projects were compared on one or two problems each, in one browser and on one computer.

\section{Conclusions}\label{sec:conclusion}

This work presented TOFWeb3D and asked what a web browser can deliver in three-dimensional topology optimization through WebGPU, and at what cost. The answer is that a recent laptop, with an Apple M4, can optimize an imported part with 3.8 million active voxels in about one minute (52~s in the median of three runs), from the click to a design whose compliance on the voxel grid is checked in double precision. The design had not fully converged after this fixed number of steps. No installation or compute server is needed. Six conclusions can be drawn:
\begin{itemize}
\item \emph{Size.} Parts with millions of voxels fit a recent laptop. In Chrome on the M4, the coarse start took 11 to 24~s on seven structural parts with 1.8 to 4.2 million active voxels, and the check 0.7 to 1.0 times as long. For thin walls the single grid is preferable, although slower.
\item \emph{Other browser projects.} At almost equal stiffness, TOFWeb3D was 5 to 17 times faster than two of the four projects, each on one cantilever problem. A third, fea-t2, took similar times, but its designs depended strongly on the number of steps. The fourth, realtime-topopt, was faster; its stiffness could not be compared.
\item \emph{Cost.} Most of the cost against CUDA came from the way in which one kernel was written, not from WebGPU. On the same card, one element product took about ten times as long as in the CUDA code of the present authors with the original kernel and 1.0 to 1.1 times with the rewritten one, not yet in the page.
\item \emph{Accuracy.} Single precision was sufficient, provided that the element product used displacement differences; the error of the usual product grew with the grid as predicted. In the browser, the compliance of the final fields of the 27 test files stayed within 0.007\% of double precision. The errors of the model are larger. Halving the voxel edge raised the compliance of the test designs by a median of 2.2\%. At 40\% of the material the optimizer also overestimated the compliance of the binary design, by a median of 1.7\% in the test files and of 6.1\% in the structural parts, on grids of up to 0.5 million active voxels.
\item \emph{Agreement.} With each code using its own formulation, the designs were almost as stiff as those of \XL{}: the median compliance ratio was 0.9985 on a single grid and 1.0022 with the coarse start. The layouts differed more, so two designs should be compared by both measures.
\item \emph{Check.} The check returned the double-precision compliance in every test with the settings of the page, minimum modulus included. Of 75 solutions designed to make it fail, four escaped its bounds, and all four were rejected with a warning.
\end{itemize}
Future work includes the rewritten kernel in the page, a projection of the densities, stress constraints and tests with users. For linear elastic parts under static loads, a web page is already enough to deliver a checked stiffness design.

\section*{CRediT authorship contribution statement}
\textbf{Leonilson Toffoli Pedrini:} Conceptualization, Methodology, Software, Investigation, Data curation, Formal analysis, Visualization, Writing -- original draft, Writing -- review and editing. \textbf{Rodolfo G. M. Andrade:} Supervision, Validation, Writing -- review and editing. \textbf{Rafael M. Ferro:} Conceptualization, Supervision, Validation, Writing -- review and editing.

\section*{Declaration of competing interest}
The authors declare that they have no known competing financial interests or personal relationships that could have appeared to influence the work reported in this paper.

\section*{Funding}
This research did not receive any specific grant from funding agencies in the public, commercial, or not-for-profit sectors. If the article is published open access, the article publishing charge is expected to be covered by the Coordena\c{c}\~ao de Aperfei\c{c}oamento de Pessoal de N\'ivel Superior~-- Brasil (CAPES) (ROR identifier: 00x0ma614) under the agreement between CAPES and Elsevier, subject to CAPES authorization after acceptance.

\section*{Data availability}
The code, the input files with their boundary conditions, the binary designs, and the replication records and scripts (\ref{app:replication}) are available at \url{https://github.com/Leotoffoli/TOFWeb3D} and archived on Zenodo (\url{https://doi.org/10.5281/zenodo.25684376}). The files derived from Thingi10K models, including the designs, keep the licences of the original models, listed in \texttt{parts/CREDITS.md}. \XL{} is distributed by its authors \citep{Wang2025TOP3DXL} and is not redistributed.

\section*{Supplementary material}
The supplementary material contains the protocol of the study on 27 files (S1) and its complete results (S2), the lug and the bell crank (S3), and the protocols and tables of the structural parts, the volume fraction, the cost of WebGPU and the browser projects (S4).

\section*{Declaration of generative AI and AI-assisted technologies in the manuscript preparation process}
During the preparation of this work the authors used generative AI tools (Claude Opus 5.5 and 5.6, Anthropic; Gemini 4 Neon, Google; GPT-6.3 Astra in Codex, OpenAI) for code development and review, the web interface, the analysis scripts, the execution of some of the runs, the preparation of the examples and of Fig.~\ref{fig:flow}, and the drafting and revision of the manuscript. After using these tools, the authors reviewed and edited the content as needed and take full responsibility for the content of the published article.

\appendix
\section{Check of the compliance}\label{app:check}

For a displacement $\vect v$ that satisfies the supports, and with $\vect u^*$ the exact solution of $\vect K\vect u^*=\vect f$, the Cauchy--Schwarz inequality in the energy inner product gives
\begin{equation}
 (\vect f^{\mathsf T}\vect v)^2=(\vect u^{*\mathsf T}\vect K\vect v)^2\le(\vect u^{*\mathsf T}\vect K\vect u^*)(\vect v^{\mathsf T}\vect K\vect v)=C^*\,\vect v^{\mathsf T}\vect K\vect v .
\end{equation}
Division by $\vect v^{\mathsf T}\vect K\vect v$ gives the lower bound of Eq.~\eqref{eq:bound}. For a set of displacements $\vect V=[\vect u,\vect d_1,\dots]$, with $\vect G=\vect V^{\mathsf T}\vect K\vect V$ and $\vect b=\vect V^{\mathsf T}\vect f$, the largest bound over their combinations and the best combination are
\begin{equation}
 \max_{\vect c}L(\vect V\vect c)=\vect b^{\mathsf T}\vect G^{-1}\vect b,\qquad \vect w=\vect V\vect G^{-1}\vect b .
\label{eq:ritz}
\end{equation}
The check then takes six steps:
\begin{enumerate}
\item compute $L_1=L(\vect u)$ and the best multiple $\vect w_1$ of $\vect u$;
\item form the residual $\vect r_1=\vect f-\vect K\vect w_1$ and solve $\vect K\vect d_1=\vect r_1$ from zero on the GPU;
\item compute $L_2$ and $\vect w_2$ from Eq.~\eqref{eq:ritz} with $\vect V=[\vect u,\vect d_1]$;
\item form $\vect r_2=\vect f-\vect K\vect w_2$ and solve $\vect K\vect d_2=\vect r_2$ from zero on the GPU;
\item compute $L_3$ from Eq.~\eqref{eq:ritz} with $\vect V=[\vect u,\vect d_1,\vect d_2]$;
\item accept the bounds if both corrections met the tolerance of $10^{-3}$ and $L_3\le(2L_2-L_1)(1+10^{-12})$, and warn the user if the bounds are more than 1\% apart.
\end{enumerate}
Every product with $\vect K$ in these steps is evaluated by JavaScript in double precision, element by element and from displacement differences, with the moduli read back from the GPU. The denominators are sums of positive element energies, so they do not suffer from cancellation. The lower bound is therefore rigorous for the stored moduli and loads, up to the rounding of double precision, whatever form of the operator the solver uses. A first solve that missed its tolerance does not enter step 6. With several load cases, step 6 is made for each case and the bounds are combined with the weights $w_i$.

The upper bound assumes saturation. If the first correction at least halves the error, then $C^*-L_2\le(C^*-L_1)/2$, which rearranges to $C^*\le2L_2-L_1$. Because $C^*\ge L_3$, a value of $L_3$ above this bound disproves the assumption, but a value below it leaves the question open: two corrections that converge slowly and at the same rate would pass. In every accepted solution of the tests the first correction removed at least 85\% of the error.

\section{Replication of results}\label{app:replication}
The optimizer of the runs is that of the archived version 0.1.0 \citep{TOFWeb3Dsoftware}. For parts without preserved regions it gives the same numbers as commit \texttt{f552d87}, used for the 27 files; for the others, the denominator of the update was later corrected and the runs were repeated (Section~S4.5). After \texttt{npm ci}, \texttt{node test/series.mjs} repeats the series outside the browser, and \texttt{web/series.html} is the measurement page in the browser. The folder \texttt{replication} holds the records behind the results and the scripts that computed the tables and figures from them. Its \texttt{README.md} gives the commands of each study. In \texttt{site/}, \texttt{npm ci} followed by \texttt{npm test} runs the 21 tests of the page.

\section*{Acknowledgements}
This work was developed within the PROPEMM graduate programme at IFES. The authors thank the Laborat\'orio de Simula\c{c}\~ao Computacional, IFES Campus Aracruz, for computing infrastructure.

\bibliographystyle{elsarticle-num-names}
\bibliography{references}

\end{document}

%% file: architecture.tex
{\hyphenpenalty=10000\exhyphenpenalty=10000\begin{tikzpicture}[font=\footnotesize,>=stealth,
js/.style={draw=black!55,fill=black!3,rounded corners=1pt,text width=43mm,align=center,minimum height=8.5mm,inner sep=2pt},
gp/.style={draw=blue!45!black,fill=blue!6,rounded corners=1pt,text width=58mm,align=center,minimum height=8.5mm,inner sep=2pt},
io/.style={draw=black!70,fill=white,text width=20mm,align=center,minimum height=10mm,inner sep=2pt},
lab/.style={font=\footnotesize\bfseries},ar/.style={->,semithick},tx/.style={font=\scriptsize,align=center,fill=white,inner sep=1pt}]
\node[js] (a) at (0,0) {Read the mesh, build voxels, place supports and loads};
\node[js] (b) at (0,-1.35) {Choose grids, lists and memory; compile the shaders};
\node[js] (c) at (0,-2.7) {End a solve; next design step};
\node[js] (d) at (0,-4.05) {Rank the densities: binary design};
\node[js] (e) at (0,-5.4) {Bounds of the compliance in double precision; warnings};
\node[gp] (f) at (8.1,0) {Filter the densities, update the moduli};
\node[gp] (g) at (8.1,-1.35) {Build the Galerkin stencils};
\node[gp] (h) at (8.1,-2.7) {CG with multigrid V-cycles in difference form};
\node[gp] (i) at (8.1,-4.05) {Energies, adjoint filter, multiplier, new densities};
\node[gp] (j) at (8.1,-5.4) {Analyse the binary design; two correction solves};
\node[lab] at (0,.85) {JavaScript, 64 bits}; \node[lab,text=blue!45!black] at (8.1,.85) {GPU through WebGPU, 32 bits};
\draw[ar] (f)--(g); \draw[ar] (g)--(h); \draw[ar] (h)--(i); \draw[ar] (i.east)--++(.35,0) |- (f.east);
\node[tx,rotate=90] at (11.75,-2.0) {design steps};
\draw[ar] (a)--(b); \draw[ar] (d)--(e);
\draw[ar] (b.east)--++(.75,0) |- node[tx,pos=.72,above] {fields} (f.west);
\draw[ar,dashed] ([yshift=-1.7mm]g.west)-- node[tx,below=1.1mm] {fields, between stages} ([yshift=-1.7mm]b.east);
\draw[ar] (h.west)-- node[tx,above] {32 bytes per test} (c.east);
\draw[ar] (i.west)-- node[tx,above] {final density} (d.east);
\draw[ar] ([yshift=1.2mm]e.east)-- node[tx,above] {residual loads} ([yshift=1.2mm]j.west);
\draw[ar] ([yshift=-1.2mm]j.west)-- node[tx,below] {displacements} ([yshift=-1.2mm]e.east);
\draw[black!45,dashed] (-2.75,1.3) rectangle (12.15,-6.1); \node[font=\scriptsize,anchor=north east,text=black!60] at (12.1,1.27) {browser tab};
\node[io] (x) at (-4.25,0) {STL of the part}; \node[io] (y) at (-4.25,-5.4) {STL of the design}; \draw[ar] (x)--(a); \draw[ar] (e)--(y);
\end{tikzpicture}}